\documentclass[11pt]{article}
\usepackage[journal=jcap,stage=submission,logging=stdout]{jsty3-author}
\usepackage{amsmath,amssymb,mathtools,bm,graphicx,booktabs,microtype,tikz}
\title{Conformal Casimir energy and the tunneling exponent of a closed universe}

\author{a,b,c}{S. Jalalzadeh}{shahramjalalzadeh@iyte.edu.tr}{0000-0003-4854-2960}

\affiliation{a}{Department of Physics, Izmir Institute of Technology, 35430 Urla, Izmir, T\"urkiye}
\affiliation{b}{Center for Theoretical Physics, Khazar University, 41 Mahsati Str., Baku, AZ1096, Azerbaijan}
\affiliation{c}{Jadara University Research Center, Jadara University, Irbid, 21110, Jordan}

\abstract{
In this paper, we assumed a closed homogeneous and isotropic universe in the presence of a cosmological constant and a conformally coupled scalar field. The regularized vacuum energy of the scalar field in the Wheeler--DeWitt equation takes the form of the radiation fluid. We showed that the resulting Casimir energy gives an inner turning radius for the tunneling wave function. As the outer turning radius increases, the radiation contribution to twice the barrier action contains $-\tfrac{1}{240}\ln S_{\rm dS}$, where $S_{\rm dS}$ is the entropy of empty de Sitter space. We obtained the finite shift in the action for fixed factor orderings with a simple limiting inner turning point. For factor ordering $q=0$, we matched the outgoing wave function of the model universe to the exact solution of the confining oscillator limit. For equal wave amplitude at the classical singularity, $a=0$, we showed that the ratio of vacuum flux to the empty de Sitter flux increases as $S_{\rm dS}^{1/240}$. Both fluxes have the leading suppression $e^{-S_{\rm dS}}$. The inner turning radius remains below the Planck length, where the anomaly trace is of the same order as the Casimir density.
\par\medskip\noindent\textbf{Keywords}\quad
quantum cosmology, Wheeler--DeWitt equation, quantum field theory on curved space, conformally coupled scalar field
}

\AtBeginDocument{\nolinenumbers}
\begin{document}


\section{Introduction}\label{sec:intro}

The Wheeler--DeWitt (WDW) equation admits different wave functions for the same classical cosmological model. Choosing the quantum state therefore requires a boundary prescription~\cite{DeWitt1967}, with a desired physical motivation. However, a problem arises in quantum cosmology of an empty closed de Sitter spacetime, where a classically forbidden interval in the scale factor separates $a=0$ from the expanding Lorentzian branch. In 1982, Vilenkin proposed that this branch is reached by quantum tunneling~\cite{Vilenkin1982}. On the other hand, Hartle and Hawking took a different approach in 1983. They defined the no-boundary wave function by a path integral over compact Euclidean geometries whose only boundary is the prescribed spatial geometry~\cite{HartleHawking1983}. Once a state prescription is chosen, the amplitude of the expanding branch depends on the terms that shape the barrier. On compact spatial sections, a matter field can contribute to that barrier even in its vacuum state. Hence, at the presence of vacuum energy, the problem is how to select the quantum state of the universe. In our closed de Sitter example, the WDW equation admits expanding and contracting waves at a large scale factor. A boundary prescription fixes their relative amplitudes. Vilenkin’s outgoing condition selects the expanding wave.

In this work, we consider a massless, conformally coupled scalar field on a closed Friedmann--Lema\^itre--Robertson--Walker (FLRW) spacetime. Regarding the $SO(4)$ symmetry of the closed spatial sections, the field has discrete modes on each spatial 3-sphere, $S^3$. In the static conformal vacuum prescription, their regularized zero-point energy is $1/(240a)$~\cite{Ford1975,Elizalde1994}, where $a$ is the scale factor. Consequently, the corresponding energy density is proportional to $a^{-4}$ and acts as radiation in the Friedmann equation. With a positive cosmological constant, this term produces an inner turning radius that stays finite as the scale factor grows. Then the question is, how does the scalar vacuum affect the wave function of the expanding branch in this limit?

At a large scale factor, the WDW equation has two oscillatory components, corresponding to expansion and contraction~\cite{DeWitt1967}. The no-boundary and tunneling proposals select different combinations of these components~\cite{HartleHawking1983,Vilenkin1982,Vilenkin1986,Vilenkin1988,Vilenkin1994,Lehners2023}. We impose Vilenkin's outgoing condition at large $a$, which selects the expanding component. A path integral construction also requires a contour for the lapse integral and a choice of quantum state for any perturbations~\cite{Feldbrugge2017,VilenkinYamada2018,VilenkinYamada2019,Honda2024,Matsui2024,ChouNishimura2025,YamadaRegularization2026}. We follow the outgoing solution of the reduced WDW equation back to small scale factor. For the factor ordering $q=0$, the boundary datum we compute is the logarithmic derivative of this solution at $a=0$.

In an interesting work, Bouhmadi-L\'opez, Garay and Gonz\'alez-D\'iaz explained the semiclassical action across the radiation barrier in terms of elliptic integrals~\cite{BouhmadiLopez2002}. Hong, Vilenkin and Winitzki investigated particle creation tunneling models in the presence of radiation~\cite{Hong2003I,Hong2003II}. In the model of de Barros and collaborators, radiation plays the role of an internal clock for computing tunneling probabilities~\cite{DeBarros2007}. Also, Yamada utilized radiation to introduce a finite throat in his model and then assumed a vanishing radiation coefficient~\cite{Yamada2026}. In this paper, we will assume a small cosmological constant ($\Lambda\to0$) at a fixed scalar vacuum coefficient. Then, the outer turning radius grows without bound, and the inner radius approaches a finite value. In quantum cosmology with a standard electromagnetic field, the canonical constraint gets a similar radiation term from the electromagnetic vacuum~\cite{Jalalzadeh2022}. In a simple model considered here, we can separate the scalar modes from the gravitational part in the WDW equation by conformal coupling for the massless scalar field. Wang, Yamada and Vilenkin investigated the impact of more general curvature couplings on the tunneling state ~\cite{WangYamadaVilenkin2019}.

At intermediate radii, the resulting radiation part contributes a term proportional to the inverse of the scale factor to the forbidden momentum. Following this, its integral provides the logarithmic correction to the barrier action, which we express in terms of the entropy of de Sitter space. In addition, factor ordering introduces an inverse-square potential. We obtain its finite contribution to the action in closed form with a simple limiting inner turning point.

For factor ordering $q=0$, we match the outgoing wave to the exact confining oscillator solution. This gives us the imaginary part of its logarithmic derivative at the origin and hence the outgoing flux for a prescribed boundary amplitude. We show that infinity is a limit-circle endpoint in the auxiliary Hilbert space. The outgoing wave function carries current there, whereas a separated self-adjoint boundary condition enforces zero net current~\cite{FeinbergPeleg1995,KontoleonWiltshire1999,Wiltshire2000,AlexandreMagueijo2023,Gielen2026}.

The calculation preserves the radiation part fixed by the static prescription. The covariantly renormalized stress tensor on a dynamical FLRW metric also contains anomaly and local curvature terms \cite{BirrellDavies1982,CappelliCoste1989,Aros2024}. These enter the effective Friedmann equation in conformal field theory cosmology 
\cite{BarvinskyKamenshchik2006,BarvinskyDeffayetKamenshchik2008,Barvinsky2015}. We evaluate the anomaly trace on the reduced solution to determine the curvature regime sampled by the barrier.

We obtain the superHamiltonian of the model in Section~\ref{sec:reduction}. In Section~\ref{sec:wdw}, we determine the regulated vacuum energy of the scalar field. Section~\ref{sec:geometry} locates the turning surfaces and evaluates the spacetime curvature there. We calculate the barrier action in Section~\ref{sec:action}, with the derivations of the logarithmic term and the finite shift due to factor ordering given in Appendices~\ref{app:asymptotic} and \ref{app:ordering}, respectively. After specifying the outgoing condition in Section~\ref{sec:sa}, we use it to compute the boundary response in Section~\ref{sec:jost}. Section~\ref{sec:discussion} explains how this response is related to the outward flux and where the semiclassical interpretation becomes limited.

Throughout, we set $\hbar=c=1$ and use the Planck mass $m_{\rm P}=G^{-1/2}$ and Planck length $\ell_{\rm P}=\sqrt{G}$.


\section{Conformal field and the canonical constraint}\label{sec:reduction}
The Einstein--Hilbert action functional with a massless conformally coupled scalar field is
\begin{equation}\label{eq:action}
 S=\int_{\mathcal M}\!d^4x\sqrt{-g}\left[\frac{1}{16\pi G}(R-2\Lambda)
 -\frac12(\nabla\phi)^2-\frac1{12}R\phi^2\right]+S_{\partial\mathcal M}.
\end{equation}
For Dirichlet boundary data, the curvature dependent boundary term is
\begin{equation}
 S_{\partial\mathcal M}=\int_{\partial\mathcal M}\!d^3x\,\sigma\sqrt{|h|}
 \left(\frac1{8\pi G}-\frac{\phi^2}{6}\right)K,
\end{equation}
where $\sigma=s^\mu s_\mu$ for the outward unit normal $s^\mu$ and $K=h^{\mu\nu}\nabla_\mu s_\nu$. We restrict the metric to the closed FLRW universes
\begin{equation}
 ds^2=-N^2(t)dt^2+a^2(t)d\Omega_3^2,
 \qquad L_{\rm dS}=\sqrt{\frac3\Lambda},
\end{equation}
where the volume of the unit 3-sphere is $2\pi^2$.

The spatial sections have $SO(4)$ symmetry. Therefore, one can expand the scalar field in orthonormal real scalar harmonics $Q_{n\ell m}$ satisfying 
\begin{equation}
 -\Delta_{S^3}Q_{n\ell m}=(n^2-1)Q_{n\ell m},
 \qquad n=1,2,\ldots,
\end{equation}
where $\Delta_{S^3}$ is the Laplacian on unit $S^3$.
For each $n$ in this relation, the remaining labels run through $\ell=0,\ldots,n-1$ and $m=-\ell,\ldots,\ell$ \cite{Lindblom2017}. Also, the degeneracy is
\begin{equation}
 d_n=\sum_{\ell=0}^{n-1}(2\ell+1)=n^2.
\end{equation}
The mode $n=1$ is spatially homogeneous and is included in the full scalar field expansion.

Regarding the above paragraph, we expand the scalar field in terms of scalar harmonics,
\begin{equation}\label{eq:expansion}
 \phi(t,\bm x)=\frac1{a(t)}\sum_{n\ell m}\chi_{n\ell m}(t)Q_{n\ell m}(\bm x).
\end{equation}
With conformal time $d\eta=Ndt/a$ and primes denoting $d/d\eta$, the
curvature is $R=6(a''/a^3+1/a^2)$. For each mode the scalar bulk
integrand becomes
$\tfrac12[(\chi')^2-n^2\chi^2-((a'/a)\chi^2)']$.
The scalar curvature boundary term cancels the total derivative. Thus, the action of the scalar field in \eqref{eq:action} reduces to
\begin{equation}\label{eq:confmodes}
 S_\phi=\frac12\sum_{n\ell m}\int d\eta
 \left[(\chi'_{n\ell m})^2-n^2\chi_{n\ell m}^2\right].
\end{equation}
Note that the frequency of conformal oscillators is $n$. Therefore, the conformal vacuum acquires no particle excitations as the scale factor evolves. Also, its $SO(4)$ invariance makes the expectation value of the energy-momentum tensor homogeneous and isotropic. Restricting the metric and lapse to FLRW retains the spatially integrated super-Hamiltonian constraint. Inhomogeneous metric perturbations and the scalar energy-momentum tensor fluctuations that would source them lie outside this reduction.

In coordinate time $t$, by inserting \eqref{eq:expansion} into action \eqref{eq:action}, the reduced Arnowitt--Deser--Misner (ADM) Lagrangian becomes
\begin{equation}\label{eq:reducedL}
 L_{\rm ADM}={}\frac{3\pi}{4G}\left[-\frac{a\dot a^2}{N}
 +Na-\frac{Na^3}{L_{\rm dS}^2}\right]+\frac12\sum_{n\ell m}\left[\frac{a}{N}\dot\chi_{n\ell m}^2
 -\frac{N}{a}n^2\chi_{n\ell m}^2\right],
\end{equation}
where a dot denotes a coordinate time derivative.
The conjugate momenta are
\begin{equation}
 P_a=-\frac{3\pi a\dot a}{2GN},\qquad
 P_{n\ell m}=\frac{a\dot\chi_{n\ell m}}{N},
\end{equation}
and the Legendre transform gives the ADM Hamiltonian
\begin{equation}\label{eq:hamadm}
 H_{\rm ADM}=N\!\left[-\frac{G}{3\pi a}P_a^2-\frac{3\pi a}{4G}
 +\frac{3\pi a^3}{4G L_{\rm dS}^2}
 +\frac{1}{2a}\sum_{n\ell m}\left(P_{n\ell m}^2+n^2\chi_{n\ell m}^2\right)\right].
\end{equation}
Variation with respect to the lapse imposes the super-Hamiltonian constraint
\begin{equation}\label{eq:constraint}
\mathcal H={}-\frac{G}{3\pi a}P_a^2-\frac{3\pi a}{4G}
 +\frac{3\pi a^3}{4GL_{\rm dS}^2}+\frac1{2a}\sum_{n\ell m}\left(P_{n\ell m}^2+n^2\chi_{n\ell m}^2\right)=0.
\end{equation}


\section{Regularized vacuum Wheeler--DeWitt equation}\label{sec:wdw}
We quantize the canonical variables in Eq.~\eqref{eq:constraint} by
\begin{equation}
 P_a\mapsto-i\frac{\partial}{\partial a},\qquad
 P_{n\ell m}\mapsto-i\frac{\partial}{\partial\chi_{n\ell m}}.
\end{equation}
The contribution of one scalar field mode to the super-Hamiltonian \eqref{eq:constraint} is
\begin{equation}\label{eq:modeham}
 \widehat h_{n\ell m}=\frac{1}{2a}\left(
 -\frac{\partial^2}{\partial\chi_{n\ell m}^2}
 +n^2\chi_{n\ell m}^2\right).
\end{equation}
In terms of the number operator $N_{n\ell m}$, one can rewrite it as
\begin{equation}\label{hoperator}
 \widehat h_{n\ell m}=\frac n a\left( N_{n\ell m}+\frac12\right),\qquad  N_{n\ell m}=C_{n\ell m}^{\dagger}C_{n\ell m},
\end{equation}
where
\begin{equation}
 \begin{split}
 C_{n\ell m}&=\sqrt{\frac n2}\left(\chi_{n\ell m}
        +\frac1n\frac{\partial}{\partial\chi_{n\ell m}}\right),\qquad
 C_{n\ell m}^{\dagger}=\sqrt{\frac n2}\left(\chi_{n\ell m}
        -\frac1n\frac{\partial}{\partial\chi_{n\ell m}}\right).
 \end{split}
\end{equation}
For the gravitational kinetic term, we use the one-parameter Hartle--Hawking--Verlinde ordering \cite{KontoleonWiltshire1999,Wiltshire2000, Jalalzadeh2020bqu}
\begin{equation}\label{eq:order}
 \frac1a P_a^2\mapsto a^{q-1}P_a a^{-q}P_a
 =-\frac1a\frac{\partial^2}{\partial a^2}
   +\frac{q}{a^2}\frac{\partial}{\partial a},\qquad q\in\mathbb R .
\end{equation}
Therefore, the WDW equation for the full set of scalar modes is
\begin{equation}\label{eq:fullwdw}
 \left[-\frac G{3\pi}\left(-\frac1a\frac{\partial^2}{\partial a^2}
      +\frac{q}{a^2}\frac{\partial}{\partial a}\right)
      -\frac{3\pi a}{4G}+\frac{3\pi a^3}{4G L_{\rm dS}^2}
      +\sum_{n\ell m}\widehat h_{n\ell m}\right]\Psi(a,\{\chi\})=0 .
\end{equation}

In the scalar field part of the above WDW equation, each oscillator in its ground state contributes $n/(2a)$ to the constraint. Since the $n$th harmonic has degeneracy $d_n=n^2$, the formal vacuum energy is
\begin{equation}\label{eq:formalvac}
 E_{\rm vac}(a)=\frac1{2a}\sum_{n=1}^{\infty}d_n n
              =\frac1{2a}\sum_{n=1}^{\infty}n^3 .
\end{equation}
Although the spatial sections are compact, the number of modes is infinite, and the sum is ultraviolet divergent. The discrete spectrum also contains a finite contribution that can be isolated by analytic continuation \cite{Elizalde1994}. To show this, we introduce the corresponding Riemann zeta function by
\begin{equation}\label{eq:zetareg}
 E_{\rm vac}(a;s)=\frac{1}{2a}\sum_{n=1}^{\infty}n^{-3s}
 =\frac{1}{2a}\zeta(3s),\qquad \operatorname{Re}s>\frac13.
\end{equation}
The series in Eq.~\eqref{eq:formalvac} corresponds formally to $s=-1$. The Riemann zeta function has a meromorphic continuation with a single simple pole at unity. Its functional equation reads
\begin{equation}
 \zeta(z)=2^z\pi^{z-1}\sin\!\left(\frac{\pi z}{2}\right)
                  \Gamma(1-z)\zeta(1-z).
\end{equation}
Using $\zeta(4)=\pi^4/90$ gives
\begin{equation}
 \zeta(-3)=\frac{\Gamma(4)}{8\pi^4}\zeta(4)=\frac1{120}.
\end{equation}
The regularized vacuum energy is therefore
\begin{equation}\label{eq:lambda}
 E_{\rm vac}^{\rm reg}(a)=\lim_{s\to-1}\frac{\zeta(3s)}{2a}
   =\frac{1}{240a},
\end{equation}
where the limit is taken after analytic continuation.

A richer explanation can be given as follows: At proper separations much smaller than $a$, the vacuum two-point function has the same leading singularity as in flat space, so we use the continuum mode integral to subtract the ultraviolet divergence of the discrete sum on $S^3$. 
Imaginary conformal time separation gives a second derivation and identifies the subtraction implicit in Eq.~\eqref{eq:lambda}. For each conformal oscillator, the vacuum correlation function is
\begin{equation}
 G_n^+(\eta,\eta')=\langle 0|\widehat\chi_n(\eta)\widehat\chi_n(\eta')|0\rangle
 =\frac{1}{2n}e^{-in(\eta-\eta')},
\end{equation}
with the remaining harmonic labels suppressed. At $\eta-\eta'=-i\delta$,
$\delta>0$, this gives
\begin{equation}
 G_{n,\delta}^+=\frac1{2n}e^{-n\delta}.
\end{equation}
Both the kinetic and potential terms contribute to the regulated conformal time energy of a mode,
\begin{equation}
 \langle a\widehat h_n\rangle_\delta
 =\left.\frac12\left(\partial_\eta\partial_{\eta'}+n^2\right)
         G_n^+(\eta,\eta')\right|_{\eta-\eta'=-i\delta}
 =\frac n2e^{-n\delta}.
\end{equation}
Restoring the degeneracy and the factor $1/a$ in the constraint yields
\begin{equation}\label{eq:splitvac}
 E_{\rm vac}(a;\delta)=\frac1{2a}\sum_{n=1}^\infty n^3e^{-n\delta}.
\end{equation}
The exponential suppresses high frequencies and tends to one for every fixed
mode. Differentiating the geometric series
\begin{equation}
 \sum_{n=1}^\infty e^{-n\delta}=\frac{1}{e^\delta-1},
\end{equation}
three times gives
\begin{equation}
 \sum_{n=1}^\infty n^3e^{-n\delta}
 =-\frac{d^3}{d\delta^3}\frac{1}{e^\delta-1}
 =\frac{e^{-\delta}(1+4e^{-\delta}+e^{-2\delta})}{(1-e^{-\delta})^4}
 =\frac{2+\cosh\delta}{8\sinh^4(\delta/2)}.
\end{equation}
At small separation,
\begin{equation}
 \sum_{n=1}^\infty n^3e^{-n\delta}
 =\frac6{\delta^4}+\frac1{120}-\frac{\delta^2}{504}+\mathcal O(\delta^4),
\end{equation}
and hence
\begin{equation}
 E_{\rm vac}(a;\delta)=\frac{3}{a\delta^4}+\frac{1}{240a}
      -\frac{\delta^2}{1008a}+\mathcal O\!\left(\frac{\delta^4}{a}\right).
\end{equation}
In a static Einstein universe of radius $a$, the Euclidean proper time separation is $\tau_E=a\delta$ and the physical frequency is $\omega_n=n/a$.
Thus
\begin{equation}
 e^{-n\delta}=e^{-\omega_n\tau_E}.
\end{equation}
At fixed proper time separation, the regulated energy becomes
\begin{equation}
 E_{\rm vac}(a;\tau_E)=\frac{3a^3}{\tau_E^4}+\frac1{240a}
 -\frac{\tau_E^2}{1008a^3}+\mathcal O\!\left(\frac{\tau_E^4}{a^5}\right).
\end{equation}
Dividing by $V(a)=2\pi^2a^3$ gives
\begin{equation}\label{eq:cutdensity}
 \rho_{\rm vac}(a;\tau_E)=\frac{3}{2\pi^2\tau_E^4}+\frac1{480\pi^2a^4}
  +\mathcal O\!\left(\frac{\tau_E^2}{a^6}\right).
\end{equation}
The divergent density is independent of $a$. Its contribution to the super-Hamiltonian is proportional to the spatial volume, as for a cosmological constant. The finite term depends on the radius of the 3-sphere.

The same distinction follows by evaluating the corresponding continuum integral with the same regulator,
\begin{equation}
 E_{\rm vac}^{\rm cont}(a;\delta)
 =\frac1{2a}\int_0^\infty dn\,n^3e^{-n\delta}
 =\frac{\Gamma(4)}{2a\delta^4}=\frac{3}{a\delta^4}.
\end{equation}
Subtracting it before removing the regulator gives
\begin{equation}\label{eq:difference}
 E_{\rm C}(a)=\lim_{\delta\to0^+}
 [E_{\rm vac}(a;\delta)-E_{\rm vac}^{\rm cont}(a;\delta)]=\frac1{240a}.
\end{equation}
The finite difference between the discrete spectrum on $S^3$ and its continuum approximation reproduces Eq.~\eqref{eq:lambda}. The corresponding density and
pressure are
\begin{equation}\label{eq:rho}
 \rho_{\rm C}=\frac{E_{\rm C}}{V}=\frac{1}{480\pi^2a^4},
 \qquad p_{\rm C}=-\frac{dE_{\rm C}/da}{dV/da}
                  =\frac{1}{1440\pi^2a^4}.
\end{equation}
Consequently,
\begin{equation}
 p_{\rm C}=\frac13\rho_{\rm C}.
\end{equation}
This vacuum contribution obeys the radiation equation of state and the perfect fluid conservation law $\dot\rho_{\rm C}+3(\dot a/a)(\rho_{\rm C}+p_{\rm C})=0$. It arises from zero point energies with all scalar occupation numbers equal to zero.

In the backreaction calculation of Vilenkin and Yamada
\cite{VilenkinYamada2019}, Eqs.~(28) and (29) replace the divergent harmonic sum by a continuum integral with a physical momentum cutoff $\Lambda_{\rm UV}$. They obtain
\begin{equation}
 \Delta\rho_{\rm vac}\simeq\frac1{4\pi^2}\int_0^{\Lambda_{\rm UV}} dk\, k^3
 =\frac{\Lambda_{\rm UV}^4}{16\pi^2}.
\end{equation}
Its coefficient depends on the regulator, but its independence of $a$ is shared by the divergent term in Eq.~\eqref{eq:cutdensity}. It can be absorbed into the cosmological constant. Retaining the discrete spectrum also gives the finite difference in Eq.~\eqref{eq:difference}.

Equation~\eqref{eq:lambda} provides the static conformal vacuum prescription \cite{Ford1975}. We should note that covariant renormalization on a dynamical FLRW spacetime also involves local gravitational terms. In four dimensions, the static Casimir energy is linked to the trace anomaly, and its value depends on the finite counterterms \cite{CappelliCoste1989,Aros2024}. For example, in the static Einstein universe, $R=6/a^2$, thus
\begin{equation}
 \int_{S^3}d^3x\sqrt h\,R^2=\frac{72\pi^2}{a}.
\end{equation}
This shows that a finite $R^2$ counterterm has the same radius dependence as the Casimir energy. The reduced WDW equation retains $E_{\rm C}(a)=1/(240a)$ in this static subtraction prescription, with $\Lambda$ the renormalized cosmological constant. Nevertheless, the finite subtraction matters even on the static cylinder. In a scheme with vanishing $\Box R$ anomaly coefficient, the cylinder energy obeys $aE_{\rm C}=3a_{\rm an}/4=1/480$ for a real conformal scalar field~\cite{HerzogHuang2013}. A finite $R^2$ term relates these assignments. In a covariant gravitational calculation, the corresponding renormalized $R^2$ coupling must be specified together with the matter energy-momentum tensor.

The vacuum sector separates as $\Psi=\psi(a)\Phi_0(\{\chi\})$ because the conformal scalar field eigenstates are independent of the scale factor. Multiplying Eq.~\eqref{eq:fullwdw} by $-3\pi m_{\rm P}^2a$ gives us the gravitational sector of the WDW equation
\begin{equation}\label{eq:wdw}
 \left[-\frac{d^2}{da^2}+\frac q a\frac{d}{da}
 +\beta^2\left(a^2-\frac{a^4}{L_{\rm dS}^2}\right)\right]\psi
 =\frac{\pi m_{\rm P}^2}{80}\,\psi,
\end{equation}
where $\beta=3\pi m_{\rm P}^2/2$. Note that the regularized vacuum fixes the right-hand side.

Multiplication by $a$ changes the natural weight of the differential expression. The gravitational kinetic term in Eq.~\eqref{eq:fullwdw} is
formally symmetric in $a^{1-q}da$, and the rescaled expression in Eq.~\eqref{eq:wdw} is formally symmetric in $a^{-q}da$. The endpoint analysis uses the latter auxiliary measure. Under the unitary map
\begin{equation}\label{eq:unitary}
 \psi(a)=a^{q/2}u(a),\qquad
 \int_0^\infty a^{-q}|\psi|^2da=\int_0^\infty|u|^2da,
\end{equation}
the first derivative disappears, 
\begin{equation}\label{eq:radial}
 \biggl[-\frac{d^2}{da^2}+\frac{g_q}{a^2}
 +\beta^2\left(a^2-\frac{a^4}{L_{\rm dS}^2}\right)\biggr]u(a)
 =\frac{\pi m_{\rm P}^2}{80}\,u(a),
 \qquad
 g_q=\frac{q(q+2)}4.
\end{equation}
Dividing by $2m_{\rm P}$ gives the auxiliary Schr\"odinger normalization with mass $m_{\rm P}$ and energy $\pi m_{\rm P}/160$. We use a quadratic gravitational kinetic term throughout. A fractional kinetic term leads to a different WDW problem \cite{JalalzadehFractional2022}.

If we define the dimensionless scale factor by
\begin{equation}\label{eq:dimensionless}
 x=\sqrt{\frac{3\pi}{2}}\,\frac{a}{\ell_{\rm P}},
\end{equation}
Eq.~\eqref{eq:radial} becomes
\begin{equation}\label{eq:master}
 \left[-\frac{d^2}{dx^2}+\frac{g_q}{x^2}+x^2-\kappa x^4\right]u(x)
 =\frac1{120} u(x), \qquad  \kappa=\frac{2\ell_{\rm P}^2}{3\pi L_{\rm dS}^2}.
\end{equation}

We measure the cosmological constant by the entropy of the empty de Sitter solution with that value of $\Lambda$ \cite{GibbonsHawking1977},
\begin{equation}\label{eq:referenceentropy}
 S_{\rm dS}=\frac{\pi L_{\rm dS}^2}{G}=\frac{3\pi}{G\Lambda},
 \qquad \kappa=\frac{2}{3S_{\rm dS}} .
\end{equation}
The large radius limit is $\kappa\to0$ at fixed $\ell_{\rm P}$ ($L_{\rm dS}\gg \ell_{\rm P}$), with the one-scalar vacuum coefficient held at $1/240$. The orderings $q$ and $-2-q$ give the same transformed equation since $g_q=[(q+1)^2-1]/4$. Equivalence of physical states would also require compatible domains and inner products.

\section{Casimir-supported Lorentzian and Euclidean geometries}\label{sec:geometry}

For one real conformal scalar, Eq.~\eqref{eq:rho} gives
$\ell_{\rm P}^4\rho_{\rm C}=(\ell_{\rm P}/a)^4/(480\pi^2)$ and
$p_{\rm C}=\rho_{\rm C}/3$. In comoving proper time ($N=1$), substituting $P_a=-3\pi a\dot a/(2\ell_{\rm P}^2)$
and $E_{\rm C}=1/(240a)$ into the super-Hamiltonian constraint gives the
Friedmann equation
\begin{equation}\label{eq:friedmann}
 \dot a^2+1=\left(\frac{a}{L_{\rm dS}}\right)^2
 +\frac{1}{180\pi}\left(\frac{\ell_{\rm P}}{a}\right)^2.
\end{equation}
The radiation coefficient is
$(8\pi\ell_{\rm P}^2/3)\rho_{\rm C}a^4=\ell_{\rm P}^2/(180\pi)$. Multiplication by $\beta=3\pi/(2\ell_{\rm P}^2)$ gives $1/120$, the vacuum term on the right-hand side of the dimensionless WDW
equation~\eqref{eq:master}.

\subsection{Turning points and Lorentzian branches}
\begin{figure}[htbp]
\centering
\includegraphics{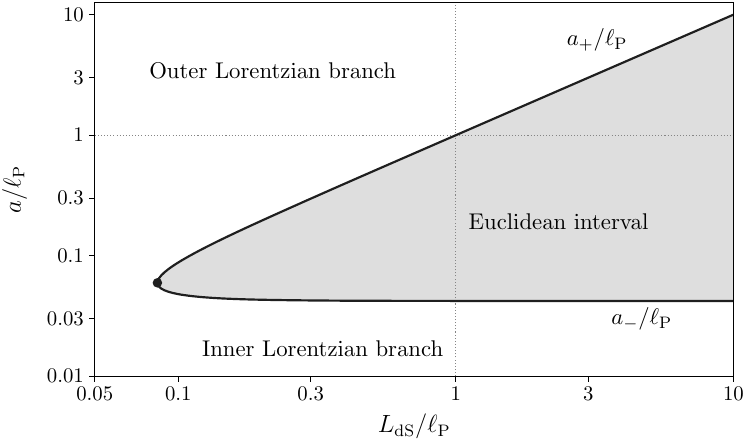}
\caption{Turning radii from Eq.~\eqref{eq:turningradii} in Planck units. Both axes are logarithmic. The shaded band is the Euclidean interval $a_-<a<a_+$. The dot marks the double root at
$L_{\rm dS}/\ell_{\rm P}=1/\sqrt{45\pi}$ and
$a/\ell_{\rm P}=1/\sqrt{90\pi}$. For smaller $L_{\rm dS}/\ell_{\rm P}$, Lorentzian evolution is allowed at every $a>0$. The dotted lines mark one Planck length on each axis.}\label{Fig}
\end{figure}

At a turning radius, $\dot a=0$ and Eq.~\eqref{eq:friedmann} is quadratic
in $(a/\ell_{\rm P})^2$. Its roots are
\begin{equation}\label{eq:turningradii}
 \left(\frac{a_\pm}{\ell_{\rm P}}\right)^2
 =\frac12\left(\frac{L_{\rm dS}}{\ell_{\rm P}}\right)^2(1\pm\Delta),
 \qquad
 \Delta=\sqrt{1-\frac{1}{45\pi}
                    \left(\frac{\ell_{\rm P}}{L_{\rm dS}}\right)^2}.
\end{equation}
Two distinct positive radii exist for $L_{\rm dS}/\ell_{\rm P}>1/\sqrt{45\pi}$. Since $L_{\rm dS}^2=3/\Lambda$, the corresponding formal bound is
$0<\Lambda\ell_{\rm P}^2<135\pi$. At $L_{\rm dS}/\ell_{\rm P}=1/\sqrt{45\pi}$,
the radii coincide at $a_-/\ell_{\rm P}=a_+/\ell_{\rm P}=1/\sqrt{90\pi}$.
For $L_{\rm dS}/\ell_{\rm P}\gg1$, Eq.~\eqref{eq:turningradii} gives
\begin{equation}\label{eq:smallradius}
 \begin{aligned}
 \left(\frac{a_-}{\ell_{\rm P}}\right)^2
   &=\frac{1}{180\pi}
     +\frac{1}{(180\pi)^2}\left(\frac{\ell_{\rm P}}{L_{\rm dS}}\right)^2
     +\mathcal O\!\left(\frac{\ell_{\rm P}^4}{L_{\rm dS}^4}\right),\\
 \left(\frac{a_+}{\ell_{\rm P}}\right)^2
   &=\left(\frac{L_{\rm dS}}{\ell_{\rm P}}\right)^2-\frac{1}{180\pi}
     -\frac{1}{(180\pi)^2}\left(\frac{\ell_{\rm P}}{L_{\rm dS}}\right)^2
     +\mathcal O\!\left(\frac{\ell_{\rm P}^4}{L_{\rm dS}^4}\right).
 \end{aligned}
\end{equation}
Rationalizing the inner root gives
$(a_-/\ell_{\rm P})^2=1/[90\pi(1+\Delta)]$. Since $0\leq\Delta<1$, the inner turning radius satisfies
$1/\sqrt{180\pi}<a_-/\ell_{\rm P}\leq1/\sqrt{90\pi}$.
The entire inner Lorentzian branch, $0<a\leq a_-$, therefore lies below one Planck length. It ends at $a=0$, where the vacuum radiation density diverges as $a^{-4}$. Figure~\ref{Fig} shows how the Euclidean interval $a_-<a<a_+$ widens as the outer branch, $a\geq a_+$, moves to larger radii.

The Lorentzian trajectories can also be obtained in elementary form.
With $y=a^2$, Eq.~\eqref{eq:friedmann} gives
\begin{equation}
 \dot y^2=\frac{4}{L_{\rm dS}^2}(y-a_-^2)(y-a_+^2).
\end{equation}
The outer and inner branches are, respectively,
\begin{align}\label{eq:lorentzian}
 \left(\frac{a_{\rm out}(t)}{\ell_{\rm P}}\right)^2
 &=\frac12\left(\frac{L_{\rm dS}}{\ell_{\rm P}}\right)^2
 \left[1+\Delta\cosh\left(\frac{2(t-t_0)}{L_{\rm dS}}\right)\right],\nonumber\\
 \left(\frac{a_{\rm in}(t)}{\ell_{\rm P}}\right)^2
 &=\frac12\left(\frac{L_{\rm dS}}{\ell_{\rm P}}\right)^2
 \left[1-\Delta\cosh\left(\frac{2(t-t_0)}{L_{\rm dS}}\right)\right].
\end{align}
The inner solution has $a^2>0$ between its singular endpoints. The outer solution has a minimum at $a_+$ and is asymptotically de Sitter. At $\Delta=0$ the equation for $y$ admits the static solution
$y=L_{\rm dS}^2/2$ and the Lorentzian trajectories
$y-L_{\rm dS}^2/2=A\exp(\pm 2t/L_{\rm dS})$ on their positive-$y$ intervals. The Euclidean segment is then static.
\subsection{Euclidean interpolation and topology}
In Euclidean proper time $t=-i\tau$, the Friedmann
equation~\eqref{eq:friedmann} becomes
\begin{equation}\label{eq:eucconstraint}
 \left(\frac{da}{d\tau}\right)^2
 =1-\left(\frac{a}{L_{\rm dS}}\right)^2
   -\frac{1}{180\pi}\left(\frac{\ell_{\rm P}}{a}\right)^2,
\end{equation}
with solution
\begin{equation}\label{eq:eucsolution}
 \left(\frac{a_E(\tau)}{\ell_{\rm P}}\right)^2
 =\frac12\left(\frac{L_{\rm dS}}{\ell_{\rm P}}\right)^2
 \left[1+\Delta\cos\left(\frac{2(\tau-\tau_0)}{L_{\rm dS}}\right)\right].
\end{equation}
For $L_{\rm dS}/\ell_{\rm P}>1/\sqrt{45\pi}$, both extrema are strictly positive and distinct. A single segment joining consecutive turning surfaces has Euclidean proper time length $\pi L_{\rm dS}/2$ and topology
\begin{equation}\label{eq:topology}
 \mathcal M_E^{\rm bridge}\simeq I\times S^3,
 \qquad \partial\mathcal M_E^{\rm bridge}
 =S^3_{a_-}\sqcup S^3_{a_+}.
\end{equation}
The solution in Eq.~\eqref{eq:eucsolution} has period $\pi L_{\rm dS}$. Extending it over a complete cycle and identifying Euclidean time gives a manifold with topology $S^1\times S^3$. Periodic CFT garland configurations share this topology and satisfy different effective equations \cite{Barvinsky2015}.

Equation~\eqref{eq:smallradius} fixes $a_-/\ell_{\rm P}\to1/\sqrt{180\pi}$ whenever $L_{\rm dS}/\ell_{\rm P}\to\infty$. In the formal limit $\ell_{\rm P}\to0$ at fixed $L_{\rm dS}$, the dimensional radius $a_-$ therefore shrinks to zero. In the limiting Euclidean solution, the lower $S^3$ collapses to a regular pole, the segment is a 4-ball $B^4$, and its double is the standard $S^4$ de Sitter instanton. The action expansion takes $L_{\rm dS}\to\infty$ at fixed $\ell_{\rm P}$. The inner radius then approaches the finite value $\ell_{\rm P}/\sqrt{180\pi}$.

\subsection{Curvature and the neglected trace anomaly}\label{subsec:anomaly} 
To assess the semiclassical approximation at each turning surface, we evaluate the curvature invariants of the reduced Lorentzian solution in Planck units. Equation~\eqref{eq:friedmann} gives
\begin{equation}
 \ell_{\rm P}^2\frac{\ddot a}{a}
 =\left(\frac{\ell_{\rm P}}{L_{\rm dS}}\right)^2
  -\frac{1}{180\pi}\left(\frac{\ell_{\rm P}}{a}\right)^4,
 \qquad \ell_{\rm P}^2 R=12\left(\frac{\ell_{\rm P}}{L_{\rm dS}}\right)^2.
\end{equation}
The Kretschmann invariant $\mathcal K$ and Euler density $E_4$ are
\begin{align}
 \ell_{\rm P}^4\mathcal K&=24\left[
    \left(\frac{\ell_{\rm P}}{L_{\rm dS}}\right)^4
    +\frac{1}{(180\pi)^2}\left(\frac{\ell_{\rm P}}{a}\right)^8\right],\\
 \ell_{\rm P}^4 E_4&=24\left[
    \left(\frac{\ell_{\rm P}}{L_{\rm dS}}\right)^4
    -\frac{1}{(180\pi)^2}\left(\frac{\ell_{\rm P}}{a}\right)^8\right].
\end{align}
As $L_{\rm dS}/\ell_{\rm P}\to\infty$, the outer turning radius satisfies $a_+/L_{\rm dS}\to1$, so $\ell_{\rm P}^4\mathcal K(a_+)
\sim24(\ell_{\rm P}/L_{\rm dS})^4$. At the inner turning surface, $\ell_{\rm P}^4\mathcal K(a_-)\to24(180\pi)^2\simeq7.67\times10^6$.

For a real conformally coupled scalar, the trace anomaly has the form
\cite{BirrellDavies1982,CappelliCoste1989,Aros2024}
\begin{equation}
 \langle T^\mu{}_{\mu}\rangle_{\rm an}
 =\frac{cW^2-a_{\rm an}E_4+b\Box R}{(4\pi)^2},
\end{equation}
where $c=1/120$, $a_{\rm an}=1/360$, and $b$ is scheme dependent.
On the reduced background $W^2=\Box R=0$, so
\begin{equation}
 \ell_{\rm P}^4\langle T^\mu{}_{\mu}\rangle_{\rm an}
 =-\frac{1}{240\pi^2}\left[
   \left(\frac{\ell_{\rm P}}{L_{\rm dS}}\right)^4
  -\frac{1}{(180\pi)^2}\left(\frac{\ell_{\rm P}}{a}\right)^8\right].
\end{equation}
At either turning radius,
$(\ell_{\rm P}/a_\pm)^2/(180\pi)=1-(a_\pm/L_{\rm dS})^2$.
The ratio to the Casimir density is therefore
\begin{equation}\label{eq:anomalyratio}
 \left.\frac{|\langle T^\mu{}_{\mu}\rangle_{\rm an}|}{\rho_{\rm C}}\right|_{a_\pm}
 =2\left|\left(\frac{a_\pm}{L_{\rm dS}}\right)^4
          -\frac{1}{(180\pi)^2}\left(\frac{\ell_{\rm P}}{a_\pm}\right)^4\right|
 =2\Delta .
\end{equation}
This ratio tends to two at both turning surfaces as
$L_{\rm dS}/\ell_{\rm P}\to\infty$. At $a_+$, both the trace and the Casimir density vanish in this limit. Relative to the
cosmological constant density $\rho_\Lambda=\Lambda/(8\pi\ell_{\rm P}^2)$, the Casimir density satisfies $\rho_{\rm C}(a_+)/\rho_\Lambda=
(L_{\rm dS}/\ell_{\rm P})^2(\ell_{\rm P}/a_+)^4/(180\pi)
\sim(\ell_{\rm P}/L_{\rm dS})^2/(180\pi)$. At $a_-$ the curvature is large, and the trace is comparable in magnitude to the Casimir density. For a conserved isotropic component with trace $T$, conservation gives $d(a^4\rho_T)/da=-a^3T$. On the reduced solution this
integrates to
\begin{equation}\label{eq:traceenergy}
 \ell_{\rm P}^4\rho_T(a)=\frac{1}{960\pi^2}\left[
   \left(\frac{\ell_{\rm P}}{L_{\rm dS}}\right)^4
   +\frac{1}{(180\pi)^2}\left(\frac{\ell_{\rm P}}{a}\right)^8\right]
   +\mathcal D\left(\frac{\ell_{\rm P}}{a}\right)^4.
\end{equation}
The trace leaves the radiation constant $\mathcal D$ undetermined. Using this energy-momentum tensor in the WDW equation would require a consistent choice of state and counterterms and a new solution for the scale factor. In CFT cosmology, anomaly terms can screen the Casimir contribution in the effective Friedmann equation \cite{BarvinskyDeffayetKamenshchik2008}. The barrier below belongs to the reduced canonical model. The signed trace ratios at the two surfaces are
$\langle T^\mu{}_\mu\rangle_{\rm an}/\rho_{\rm C}=+2\Delta$ at $a_-$ and $-2\Delta$ at $a_+$. At the inner surface, the large curvature resides in the traceless Ricci tensor even though $R=12/L_{\rm dS}^2$ is small for large $L_{\rm dS}$. The trace comparison diagnoses the breakdown of curvature control there. The contribution to the Friedmann constraint also depends on the radiation integration constant in the conserved energy density.

\section{Canonical barrier action and its logarithmic term}\label{sec:action}

In the WKB approximation of Eq.~\eqref{eq:master}, the turning
points at $x>0$ obey
\begin{equation}\label{eq:cubic}
 \kappa y^3-y^2+\frac{y}{120}-g_q=0,\qquad y=x^2.
\end{equation}
At sufficiently small $\kappa>0$, a fixed $g_q<0$ gives two positive roots and one negative root. In the same limit, a fixed $0<g_q<1/57600$ gives three positive roots and a second forbidden interval next to the origin. In either case the outer barrier lies between the middle and largest roots in $y$. At $g_q=0$, multiplication by $y$ introduces the root $y=0$, which must be discarded. The remaining two roots give the geometric turning radii of Sec.~\ref{sec:geometry}. Since
$g_q=q(q+2)/4$, this identification holds for $q=0$ and $q=-2$.
\subsection{Zero inverse-square coupling}
For $g_q=0$, Eq.~\eqref{eq:cubic} gives
\begin{equation}\label{eq:yplusminus}
 y_\pm=\frac{1\pm\sqrt{1-\kappa/30}}{2\kappa},\qquad
 x_\pm=\sqrt{y_\pm},\qquad
 \left(\frac{a_\pm}{\ell_{\rm P}}\right)^2=\frac{2y_\pm}{3\pi}.
\end{equation}
The discriminant agrees with that in Eq.~\eqref{eq:turningradii} because
$\kappa/30=(\ell_{\rm P}/L_{\rm dS})^2/(45\pi)$. A barrier of nonzero width requires $0<\kappa<30$, or $L_{\rm dS}/\ell_{\rm P}>1/\sqrt{45\pi}$.

We write $I_0(\kappa)=I(\kappa,1/120)$, with the subscript denoting vanishing inverse-square coupling and the second argument denoting the dimensionless energy. The leading WKB action can be written in either the canonical coordinate or the scale factor,
\begin{equation}\label{eq:barrier}
 \begin{aligned}
 I_0(\kappa)
 &=\int_{x_-}^{x_+}\!dx\,\sqrt{x^2-\kappa x^4-\frac{1}{120}}\\
 &=\frac{3\pi}{2}\int_{a_-}^{a_+}\frac{da}{\ell_{\rm P}}\,
   \frac{a}{\ell_{\rm P}}\sqrt{1-\left(\frac{a}{L_{\rm dS}}\right)^2
   -\frac{1}{180\pi}\left(\frac{\ell_{\rm P}}{a}\right)^2}.
 \end{aligned}
\end{equation}
The square root in the second line is the Euclidean proper time speed $|da_E/d\tau|$ from Eq.~\eqref{eq:eucconstraint}, evaluated at $a_E=a$.
With $y=x^2$, the first line becomes
\begin{equation}
 I_0=\frac{\sqrt{\kappa}}{2}\int_{y_-}^{y_+}\!dy\,
 \frac{\sqrt{(y-y_-)(y_+-y)}}{\sqrt{y}}.
\end{equation}
An elliptic integral expression for the primitive in the forbidden region appears in Eq.~(5.9) of Ref.~\cite{BouhmadiLopez2002}.
For the definite integral, $y=y_-+(y_+-y_-)t$ gives Euler's integral for the hypergeometric function. With $B(3/2,3/2)=\pi/8$, the result is
\begin{equation}\label{eq:hypergeom}
 I_0=\frac{\pi\sqrt{\kappa}\,(y_+-y_-)^2}{16\sqrt{y_-}}\,
 {}_2F_1\!\left(\frac12,\frac32;3;-\frac{y_+-y_-}{y_-}\right).
\end{equation}
This is an exact evaluation of the leading canonical action. As $\kappa\to0$, $x_-\to1/\sqrt{120}$ and
$a_-/\ell_{\rm P}\to1/\sqrt{180\pi}$, while $a_+/L_{\rm dS}\to1$. Section~\ref{subsec:jostmatch} uses the exact oscillator solution near the inner endpoint to fix the outgoing amplitude.

At the scalar vacuum energy, the large radius expansion derived in Appendix~\ref{app:asymptotic} reads
\begin{equation}\label{eq:asymptoticI}
 I_0(\kappa)=\frac{1}{3\kappa}
 +\frac{1}{480}\left[\ln\!\left(\frac{\kappa}{1920}\right)-1\right]
 +\mathcal O\!\left(\kappa|\ln\kappa|\right).
\end{equation}
For use at a general positive dimensionless energy $E$, the rescaling $x=\sqrt{120E}\,s$ gives $I(\kappa,E)=120E\,I_0(120E\kappa)$ whenever
the two turning points exist. The reference entropy in
Eq.~\eqref{eq:referenceentropy} is
$S_{\rm dS}=\pi(L_{\rm dS}/\ell_{\rm P})^2
=3\pi/(\Lambda\ell_{\rm P}^2)=2/(3\kappa)$. It follows that
\begin{equation}\label{eq:entropylog}
 2I_0=S_{\rm dS}-\frac{\ln(2880S_{\rm dS})+1}{240}
 +\mathcal O\!\left(\frac{\ln S_{\rm dS}}{S_{\rm dS}}\right).
\end{equation}
The leading term equals the empty de Sitter result, $2I(\kappa,0)=S_{\rm dS}$.
The scalar contributes $-\tfrac{1}{240}\ln S_{\rm dS}$ to $2I_0$,
so the canonical barrier factor is
\begin{equation}\label{eq:tunnelingfactor}
 e^{-2I_0}=(2880e\,S_{\rm dS})^{1/240}e^{-S_{\rm dS}}
 \left[1+\mathcal O\!\left(\frac{\ln S_{\rm dS}}{S_{\rm dS}}\right)\right].
\end{equation}
 The logarithm arises in the WDW action.
\subsection{Ordering dependence of the finite term}\label{subsec:generalq}
Let $g=g_q$ and $g_*=1/57600$. For fixed $g<g_*$ and sufficiently small $\kappa$, denote the endpoints of the outer forbidden interval by $x_b(g,\kappa)$ and $x_+(g,\kappa)$. Its action is
\begin{equation}\label{eq:generalaction}
 I_g(\kappa)=\int_{x_b}^{x_+}\!dx\,p_{B,g}(x),\qquad
 p_{B,g}(x)=\sqrt{x^2-\kappa x^4-\frac{1}{120}+\frac{g}{x^2}}.
\end{equation}
As $\kappa\to0$, the outer endpoint satisfies $x_+\sim\kappa^{-1/2}$.
The corresponding inner radius $a_b=\sqrt{2/(3\pi)}\,\ell_{\rm P}x_b$
stays finite in Planck units,
\begin{equation}\label{eq:innergeneral}
 x_b^2\longrightarrow r_+(g),\qquad
 r_\pm(g)=\frac{1\pm\sqrt{1-57600g}}{240},\qquad
 \frac{a_b}{\ell_{\rm P}}\longrightarrow
 \sqrt{\frac{2r_+(g)}{3\pi}} .
\end{equation}
In the overlap $1\ll x\ll\kappa^{-1/4}$, the forbidden momenta satisfy
\begin{align}\label{eq:overlapmomentum}
 p_{B,0}
 &=x-\frac{1}{240x}+\mathcal O(x^{-3}+\kappa x^3),\nonumber\\
 p_{B,g}-p_{B,0}
 &=\frac{g}{x^2(p_{B,g}+p_{B,0})}
 =\frac{g}{2x^3}\bigl[1+\mathcal O(x^{-2}+\kappa x^2)\bigr].
\end{align}
The radiation correction integrates to a logarithm of radii through $dx/x=da/a$. The ordering correction falls as $x^{-3}$ and has a convergent integral at large $x$.

To include the shift of the turning points, we differentiate the action
with its moving endpoints before taking the large-radius limit. Since $p_{B,g}$ vanishes at both endpoints, only the derivative of the integrand
contributes. With $y_b=x_b^2$ and $y_+=x_+^2$, one obtains
\begin{equation}\label{eq:gderivative}
 \frac{\partial I_g}{\partial g}
 =\frac14\int_{y_b}^{y_+}
 \frac{dy}{y\sqrt{y^2-\kappa y^3-y/120+g}} .
\end{equation}
The square root singularities are integrable at both endpoints. The derivative has the limit
\begin{equation}\label{eq:limitderivative}
 \lim_{\kappa\to0^+}\frac{\partial I_g}{\partial g}
 =\frac14\int_{r_+}^{\infty}\frac{dy}{y\sqrt{(y-r_+)(y-r_-)}}
 =\frac14\int_0^{1/r_+}\frac{dv}{\sqrt{1-v/120+gv^2}},
\end{equation}
where $v=1/y$. Appendix~\ref{app:ordering} establishes convergence uniformly on compact subsets of $g<g_*$, so this limit can be integrated
in $g$. Introduce
\begin{equation}
 t=240\sqrt{-g}\quad(g<0),\qquad
 z=240\sqrt{g}\quad(0<g<g_*).
\end{equation}
The finite shift
$\mathcal C(g,1/120)=\lim_{\kappa\to0^+}[I_g(\kappa)-I_0(\kappa)]$ is
\begin{equation}\label{eq:Cgeneral}
 \mathcal C(g,1/120)=\frac{1}{480}
 \begin{cases}
  -F_-(t), & g<0,\\
  0,       & g=0,\\
  F_+(z),  & 0<g<g_*,
 \end{cases}
\end{equation}
with
\begin{align}
 F_-(t)&=t\arctan t-\frac12\ln(1+t^2),\nonumber\\
 F_+(z)&=z\operatorname{artanh}z+\frac12\ln(1-z^2).
\end{align}
For each fixed $g<g_*$, the barrier action is therefore
\begin{equation}\label{eq:generalI}
 I_g(\kappa)=\frac{1}{3\kappa}
 +\frac{1}{480}\left[\ln\!\left(\frac{\kappa}{1920}\right)-1\right]
 +\mathcal C(g,1/120)+o(1).
\end{equation}
In terms of the reference entropy and the de Sitter radius in Planck
units, this is
\begin{equation}\label{eq:generalentropy}
 \begin{aligned}
 2I_g
 &=S_{\rm dS}-\frac{\ln(2880 S_{\rm dS})+1}{240}
   +2\mathcal C(g,1/120)+o(1)\\
 &=\pi\left(\frac{L_{\rm dS}}{\ell_{\rm P}}\right)^2
   -\frac{1}{120}\ln\!\left(\frac{L_{\rm dS}}{\ell_{\rm P}}\right)
   -\frac{\ln(2880\pi)+1}{240}+2\mathcal C(g,1/120)+o(1).
 \end{aligned}
\end{equation}
The coefficient of $\ln(L_{\rm dS}/\ell_{\rm P})$ is twice that of $\ln S_{\rm dS}$ because $S_{\rm dS}$ is proportional to $L_{\rm dS}^2$ at fixed $\ell_{\rm P}$. Both coefficients are independent of the ordering throughout the stated range.

For real $q$, the condition $g_q<g_*$ is exactly
$|q+1|<\sqrt{1+1/14400}$. The two endpoints are approximately
$-2.00003472$ and $0.00003472$. The integrand in
Eq.~\eqref{eq:limitderivative} is positive, thus $\mathcal C(g,1/120)$ increases strictly with $g$. Factor ordering lowers the outer action for $-2<q<0$ and raises it in the two admissible intervals with $g_q>0$. The orderings $q=0$ and $q=-2$ give the same action. At fixed $g<g_*$,
the ratio of canonical barrier factors satisfies
\begin{equation}\label{eq:orderingratio}
 \lim_{\kappa\to0^+}\frac{e^{-2I_g(\kappa)}}{e^{-2I_0(\kappa)}}
 =e^{-2\mathcal C(g,1/120)}.
\end{equation}
For $|g|\ll g_*$, Eq.~\eqref{eq:Cgeneral} gives
$\mathcal C(g,1/120)=60g+576\,000g^2+\mathcal O(|g|^3)$.
At the upper edge $\mathcal C(g,1/120)\to(\ln2)/480$ as $g\uparrow g_*$,
although its derivative diverges. This statement takes $\kappa\to0$ first. At $g=g_*$, the two finite roots coincide at $y=1/240$ in the limiting polynomial. Their splitting for positive $\kappa$ is given in Appendix~\ref{app:ordering}. A boundary flux also depends on the wave function at the small scale factor. The following sections determine it for $q=0$.


\section{The positive half-line and an outgoing state}\label{sec:sa}
The action $I_g$ of Sec.~\ref{sec:action} gives the leading WKB suppression across the outer barrier. With $x=\sqrt{3\pi/2}\,a/\ell_{\rm P}$, one has $\kappa x^2=(a/L_{\rm dS})^2$, so the quartic term dominates the quadratic term for $a\gg L_{\rm dS}$. In this regime, the expanding and contracting waves are both square-integrable in the auxiliary measure $dx$, but they carry opposite currents. Vilenkin's outgoing condition selects the expanding wave \cite{Vilenkin1986,Vilenkin1994}. Its conserved current constrains the relative phase of the coefficients in the small scale factor expansion.
\subsection{Endpoint classification}
Let $H_{\min}$ be the closure in $L^2((0,\infty),dx)$ of the operator on the left of Eq.~\eqref{eq:master}, initially defined on $C_0^\infty(0,\infty)$. The scalar vacuum fixes the real spectral value at $1/120$. At the origin the indicial equation is $s(s-1)=g_q$, with $g_q=q(q+2)/4=\nu^2-1/4$ and $\nu=|q+1|/2$. For $\nu>0$ choose real Frobenius solutions $f_\pm$ normalized by their leading powers,
\begin{equation}\label{eq:frobenius}
 u(x)=A f_+(x)+B f_-(x),\qquad
 f_\pm(x)\sim x^{1/2\pm\nu}\quad(x\to0^+).
\end{equation}
For $q=0,-2$ the origin is regular, and the basis can be chosen with
$f_+(x)=x+\mathcal O(x^3)$ and $f_-(x)=1+\mathcal O(x^2)$.
At $q=-1$ the indicial roots coincide. A real basis then has leading terms $\sqrt{x}$ and $\sqrt{x}\ln(x/x_\star)$, where $x_\star>0$ is a dimensionless reference scale.

The larger-power solution is always square integrable at the origin. For $\nu>0$, the squared modulus of the smaller-power solution behaves as $x^{1-2\nu}$. Its integral converges precisely for $\nu<1$ and diverges logarithmically at $\nu=1$.
Subleading logarithms at resonant roots leave this test unchanged. At $\nu=0$ both solutions are square integrable. Weyl's endpoint
criterion~\cite{ReedSimon2} therefore gives
\begin{equation}\label{eq:sa0}
 x=0:\quad
 \begin{cases}
  \text{limit circle}, & -3<q<1,\\
  \text{limit point},  & q\leq-3\ \text{or}\ q\geq1 .
 \end{cases}
\end{equation}
The most attractive coupling in the ordering family is $g_q=-1/4$, attained at $q=-1$. The orderings $g_q<1/57600$ for which the outer barrier has a simple inner turning point as $\kappa\to0^+$ (Sec.~\ref{subsec:generalq}) form a proper subset of the limit circle range at the origin.

At infinity the potential behaves as $-\kappa x^4$. The two independent solutions have the WKB asymptotics
\begin{equation}
 u_\pm(x)\sim\frac{1}{\kappa^{1/4}x}
 \exp\!\left[\pm i\left(\frac{\sqrt{\kappa}}{3}x^3
 -\frac{x}{2\sqrt{\kappa}}+\mathcal O(x^{-1})\right)\right].
\end{equation}
Replacing the real energy $1/120$ by a nonreal spectral parameter $z$ changes the local momentum by $\mathcal O(x^{-2})$. The resulting phase difference has a finite limit as $x\to\infty$, so both solutions remain square integrable there, including for $z=\pm i$. Infinity is thus a limit circle for every real $q$. Each limit circle endpoint contributes one to each deficiency index of $H_{\min}$. This gives
\begin{equation}\label{eq:defindices}
 (n_+,n_-)=
 \begin{cases}
  (2,2), & -3<q<1,\\
  (1,1), & q\leq-3\ \text{or}\ q\geq1 .
 \end{cases}
\end{equation}
\subsection{Outgoing condition and conserved current}
In proper time ($N=1$), the classical conjugate momentum conjugate to the scale factor is
$P_a=-3\pi a\dot a/(2\ell_{\rm P}^2)$. Equivalently, the momentum conjugate to $x$ is
$P_x=(da/dx)P_a=-x\dot a$, so an expanding universe has $P_x<0$. In the outer oscillatory region, take the positive square root
\begin{equation}\label{eq:momentum}
 p(x)=\sqrt{\kappa x^4-x^2+\frac{1}{120}-\frac{g_q}{x^2}},
 \qquad S(x)=\int_{x_0}^{x}p(s)\,ds ,
\end{equation}
with $x_0$ in the same region. For $g_q=0$, Eq.~\eqref{eq:friedmann}
gives $p(x)=x|\dot a|$. For any fixed $q$, the ordering term $g_q/x^2$
is negligible at infinity compared with $\kappa x^4$. The expanding branch has phase derivative $-p$ there, and Vilenkin's condition is
\begin{equation}\label{eq:outgoing}
 u_{\rm out}(x)\sim\frac{e^{-iS(x)}}{\sqrt{p(x)}},
 \qquad x\to\infty .
\end{equation}
We call the exact solution specified by this asymptotic condition the \emph{outgoing Jost solution}. Changing $x_0$ changes its overall phase.

At the real vacuum energy, the reduced equation
conserves the current
\begin{equation}\label{eq:current}
 j=\frac{u^*u'-u\,u'^*}{2i},\qquad j'=0 ,
\end{equation}
where a prime denotes $d/dx$.
The normalization in Eq.~\eqref{eq:outgoing} gives $j=-1$, and the complex conjugate solution carries $j=+1$. A superposition $u=c_+u_{\rm out}^*+c_-u_{\rm out}$ has $j=|c_+|^2-|c_-|^2$. A separated self-adjoint boundary condition at infinity sets this current to zero and requires equal magnitudes for the expanding and contracting components. It therefore excludes the purely outgoing solution.

When both endpoints are limit circle, a self-adjoint extension can couple their boundary data. With $W(f,h)=fh'-f'h$, Green's identity requires $W(u^*,v)|_{\infty}=W(u^*,v)|_{0}$ for every pair $u,v$ in the domain. For $v=u$ this permits $j(\infty)=j(0)\ne0$. These statements concern the auxiliary operator in $L^2(dx)$. A physical inner product for the WDW equation requires a separate prescription~\cite{FeinbergPeleg1995,AlexandreMagueijo2023,Gielen2026}.

For $0<\nu<1$, the real basis in Eq.~\eqref{eq:frobenius} has
$W(f_+,f_-)=-2\nu$. The current at the origin is therefore
\begin{equation}\label{eq:coeffcurrent}
 j(0)=-2\nu\,\operatorname{Im}(A^*B).
\end{equation}
At $q=-1$, write $u$ in the real basis with leading terms
$\sqrt{x}$ and $\sqrt{x}\ln(x/x_\star)$, with coefficients $A$ and
$B$, respectively. Its Wronskian is unity, giving
\begin{equation}
 j(0)=\operatorname{Im}(A^*B).
\end{equation}
Note that a changing $x_\star$ results in a shift on $A$ by a real multiple of $B$ and consequently leaves the current invariant. Also, on either basis, a nonzero current requires a nonreal coefficient ratio, $A/B$. At the vacuum energy, each locally square-integrable solution is a complex multiple of a real solution and has zero current. This implies that the outgoing solution is locally square-integrable at the origin for $-3<q<1$. At the ordering $q=0$, the condition $j(0)=-1$ implies $u_{\rm out}(0)\ne0$. The orderings $q=0$ and $q=-2$ produce the same transformed potential; however, the original wave function is $\psi=u$ for $q=0$ and $\psi\propto u/x$ for $q=-2$. At $q=-2$, the finiteness of $\psi(0)$ requires vanishing $u$ at $a=0$. The result is zero current at the regular endpoint. The boundary response below is defined for $q=0$. Section~\ref{sec:jost} computes the logarithmic derivative $u_{\rm out}'(0)/u_{\rm out}(0)$. 


\section{Reference solution and outgoing Jost data}\label{sec:jost}
As $L_{\rm dS}/\ell_{\rm P}\to\infty$, the potential approaches $x^2+g_q/x^2$. For $q=0$ the outer turning radius grows with $L_{\rm dS}$, while the inner radius approaches $\ell_{\rm P}/\sqrt{180\pi}$. Matching the outgoing wave inside the barrier to the exact decaying oscillator solution fixes its amplitude at the origin. We compare the outgoing flux per unit squared boundary amplitude with its empty de Sitter value at the same positive cosmological constant.
\subsection{The confining limit}\label{subsec:reference}
For one real conformal scalar, the $\kappa=0$ WDW equation
reduces to a singular oscillator. We parametrize its solutions by $\nu$
and $\alpha$,
\begin{gather}
 \left[-\frac{d^2}{dx^2}+\frac{g_q}{x^2}+x^2\right]u_0
 =\frac{1}{120}\,u_0 ,\\
 \nu=\frac{|q+1|}{2},\qquad
 \alpha=\frac{1+\nu}{2}-\frac{1}{480}.
\end{gather}
With $w=x^2$, the substitution $u_0=x^{1/2+\nu}e^{-w/2}F(w)$ gives
$wF''+(1+\nu-w)F'-\alpha F=0$, where these derivatives are taken
with respect to $w$. Tricomi's solution $U(\alpha,1+\nu,w)\sim w^{-\alpha}$
at large positive $w$ gives the decaying mode~\cite{DLMF},
\begin{equation}\label{eq:tricomi}
 u_0(x)=x^{1/2+\nu}e^{-x^2/2}U(\alpha,1+\nu,x^2).
\end{equation}
For $0<\nu<1$, the connection formula for $U$ gives the two terms
needed at the origin,
\begin{equation}
 u_0(x)=\frac{\Gamma(\nu)}{\Gamma(\alpha)}x^{1/2-\nu}
       +\frac{\Gamma(-\nu)}{\Gamma(\alpha-\nu)}x^{1/2+\nu}
       +\mathcal O(x^{5/2-\nu}).
\end{equation}
Multiplication by $x^{q/2}$ in Eq.~\eqref{eq:unitary} gives
$\psi=C_0+C_1x^{q+1}+\cdots$. The constant comes from the lower power
of $u_0$ for $q>-1$ and the higher power for $q<-1$. For $C_0\ne0$,
\begin{equation}\label{eq:r0general}
 \mathcal R_{\rm conf}(q,1/120)=\frac{C_1}{C_0}=
 \begin{cases}
 \dfrac{\Gamma(-\nu)\Gamma(\alpha)}
       {\Gamma(\nu)\Gamma(\alpha-\nu)}, & -1<q<1,\\[3mm]
 \dfrac{\Gamma(\nu)\Gamma(\alpha-\nu)}
       {\Gamma(-\nu)\Gamma(\alpha)}, & -3<q<-1 .
 \end{cases}
\end{equation}
At $\nu=239/240$, one has $\alpha-\nu=0$. The simple zero of
$1/\Gamma(\alpha-\nu)$ then removes the $x^{1/2+\nu}$ term.
Consequently, the ratio has a pole at
$q=-359/120$, where $C_0=0$, and a zero at $q=119/120$, where $C_1=0$. The coefficient pair specifies the solution at both orderings.

At $q=-1$ the powers coincide. Using the same dimensionless reference
scale $x_\star>0$ as in Sec.~\ref{sec:sa}, write
$\psi=C_0+C_{\log}\ln(x/x_\star)+o(1)$. The small-$w$ expansion
of $U(239/480,1,w)$~\cite{DLMF} gives
\begin{equation}\label{eq:criticalcoefficients}
 (C_0,C_{\log})\ \propto\
 \left(2\ln x_\star+\psi_{\rm dig}(239/480)+2\gamma_{\rm E},\,2\right),
\end{equation}
where $\psi_{\rm dig}=\Gamma'/\Gamma$ and $\gamma_{\rm E}$ is Euler's constant. Changing $x_\star$ shifts the constant term by a real
multiple of $C_{\log}$.

At the regular ordering $q=0$ one has $\psi=u_0$, so the coefficient ratio is the logarithmic derivative with respect to $x$,
\begin{equation}\label{eq:r0q0}
 \mathcal R_{\rm conf}(0,1/120)=\frac{u_0'(0)}{u_0(0)}
 =-2\,\frac{\Gamma(359/480)}{\Gamma(119/480)} .
\end{equation}
\subsection{Outgoing Jost solution at positive cosmological constant}
For $q=0$, let $u_{\rm out}$ be the scalar field vacuum
solution satisfying Eq.~\eqref{eq:outgoing}. Its boundary datum is
\begin{equation}\label{eq:rjost}
 \mathcal R_{\rm C}(\kappa)\equiv\mathcal R(\kappa,1/120)
 =\frac{u_{\rm out}'(0)}{u_{\rm out}(0)} .
\end{equation}
At this regular endpoint $j=-1$ implies $u_{\rm out}(0)\ne0$.
The conserved current in Eq.~\eqref{eq:current} gives
\begin{equation}\label{eq:imexact}
 -\operatorname{Im}\mathcal R_{\rm C}(\kappa)
 =\frac{-j}{|u_{\rm out}(0)|^2}
 =\frac{1}{|u_{\rm out}(0)|^2}.
\end{equation}
The first equality holds for any normalization of the outgoing wave. The last uses unit current magnitude.

\subsection{Asymptotic prefactor for \texorpdfstring{$q=0$}{q=0}}
\label{subsec:jostmatch}
For $q=0$, Eq.~\eqref{eq:tricomi} fixes both the large-$x$
normalization and the boundary value of the decaying mode,
\begin{align}
 u_0(x)&=x e^{-x^2/2}U(359/480,3/2,x^2),\\
 u_0(x)&\sim x^{-119/240}e^{-x^2/2},\qquad x\to\infty,\\
 u_0(0)&=\frac{\sqrt{\pi}}{\Gamma(359/480)} .
\end{align}
We use the forbidden momentum $p_B(x)=\sqrt{x^2-\kappa x^4-1/120}$ and its integral $I_0(\kappa)$ from Eq.~\eqref{eq:barrier}. In the variable $z=\sqrt{\kappa}\,x=a/L_{\rm dS}$, the equation is $-\kappa^2 u_{zz}+(z^2-z^4-\kappa/120)u=0$. The outer turning point approaches the simple zero at $z=1$, where the local solutions have Airy asymptotics~\cite{DLMF}. Taking the Airy argument positive on the forbidden side, the combination $\mathrm{Bi}-i\,\mathrm{Ai}$ gives the outgoing phase $e^{-iS}$ on the allowed side. Up to an overall phase,
the leading Airy connection inside the barrier is
\begin{equation}\label{eq:airyconnection}
 \frac{1}{\sqrt{p_B(x)}}\left(e^{K(x)}-\frac{i}{2}e^{-K(x)}\right),
 \qquad K(x)=\int_x^{x_+}p_B(s)\,ds .
\end{equation}
The component that grows toward the origin has unit coefficient for $j=-1$. In the overlap $1\ll x\ll\kappa^{-1/4}$ it gives, with this
phase convention,
\begin{equation}
 u_{\rm out}(x)\sim
 \frac{e^{I_0(\kappa)}}{\sqrt{p_B(x)}}
 \exp\!\left[-\int_{1/\sqrt{120}}^x \sqrt{s^2-1/120}\,ds\right].
\end{equation}
In physical units this overlap corresponds to
$\ell_{\rm P}\ll a\ll\sqrt{\ell_{\rm P}L_{\rm dS}}$ up to fixed numerical factors. For example, choose $x=M=\kappa^{-1/8}$. Replacing the inner endpoint and momentum by their $\kappa=0$ values changes the integral up to $M$ by $\mathcal O(\kappa M^4)=o(1)$. On $M\le x\le c/\sqrt{\kappa}$ for fixed $0<c<1$, $p_B$ is of order $x$ and $(p_B^{-1/2})''/p_B^{-1/2}=\mathcal O(x^{-2})$.
The WKB error integral on this interval is $\mathcal O(M^{-2})$.

The elementary integral in the overlap has the expansion
\begin{equation}
 \begin{aligned}
 \int_{1/\sqrt{120}}^x\!\sqrt{s^2-1/120}\,ds
 &=\frac{x}{2}\sqrt{x^2-1/120}
   -\frac{1}{240}\ln\!\left[\sqrt{120}
              \left(x+\sqrt{x^2-1/120}\right)\right]\\
 &=\frac{x^2}{2}-\frac{\ln x}{240}
   -\frac{1+\ln 480}{480}+\mathcal O(x^{-2}).
 \end{aligned}
\end{equation}
The logarithm supplies a factor $x^{1/240}$, which combines with
$p_B^{-1/2}\sim x^{-1/2}$ to give $x^{-119/240}$. The constant term fixes the magnitude of the matching coefficient,
\begin{equation}
 D_\kappa=\frac{u_{\rm out}(M)}{u_0(M)},\qquad
 |D_\kappa|=e^{I_0(\kappa)}A_{\rm C}[1+o(1)],\qquad
 A_{\rm C}=(480e)^{1/480}.
\end{equation}

To carry this normalization to $x=0$, write $u_{\rm out}=D_\kappa u_0v$. The integral representation of $U$ and the value $u_0(0)$ above give $u_0>0$ on $[0,\infty)$~\cite{DLMF}. The two wave equations imply
\begin{equation}\label{eq:matchidentity}
 (u_0^2v')'=-\kappa x^4u_0^2 v .
\end{equation}
By construction $v(M)=1$. The logarithmic slopes of both modes at $M$
are $-M[1+o(1)]$, so $v'(M)=o(M)$. The large-$x$ form of $u_0$ gives
$u_0(s)^2\int_0^s u_0(t)^{-2}dt=\mathcal O((1+s)^{-1})$.
Integrating Eq.~\eqref{eq:matchidentity} twice from $M$ therefore gives
\[
 \sup_{0\le x\le M}|v(x)-1|
 \le o(1)+\mathcal O(\kappa M^4)\sup_{0\le x\le M}|v(x)|.
\]
Since $\kappa M^4\to0$, $v\to1$ uniformly on $[0,M]$. One integration of Eq.~\eqref{eq:matchidentity} also gives $v'\to0$ on every fixed compact interval. Hence $\operatorname{Re}\mathcal R_{\rm C}(\kappa)$ approaches Eq.~\eqref{eq:r0q0}. The imaginary part follows directly from the conserved current and the matched amplitude at the origin,
\begin{equation}\label{eq:jostpref}
 -\operatorname{Im}\mathcal R_{\rm C}(\kappa)
 \sim\frac{\Gamma^2(359/480)}{\pi}\,(480e)^{-1/240}e^{-2I_0(\kappa)} .
\end{equation}
The barrier factor in Eq.~\eqref{eq:tunnelingfactor} supplies
$(2880eS_{\rm dS})^{1/240}e^{-S_{\rm dS}}$. Combining the two factors and using $S_{\rm dS}=2/(3\kappa)=\pi(L_{\rm dS}/\ell_{\rm P})^2$ gives
\begin{equation}\label{eq:jostentropy}
 -\operatorname{Im}\mathcal R_{\rm C}
 \sim\frac{\Gamma^2(359/480)}{\pi}\,
       (6S_{\rm dS})^{1/240}e^{-S_{\rm dS}} .
\end{equation}
A logarithmic derivative with respect to $a$ equals the one with respect to $x$ multiplied by $\sqrt{3\pi/2}/\ell_{\rm P}$.

\subsection{Comparison at equal cosmological constant}\label{subsec:comparison}
Keep $q=0$ and the same $L_{\rm dS}$ in both models. For empty de Sitter space, set the Casimir energy to zero and denote the corresponding logarithmic derivative by $\mathcal R_{\rm dS}(\kappa)=\mathcal R(\kappa,0)$.
The inner turning point is now at the origin. The forbidden action from an overlap point $x$ to the outer turning point is
\begin{equation}\label{eq:emptyoverlap}
 \int_x^{1/\sqrt{\kappa}}\!s\sqrt{1-\kappa s^2}\,ds
 =\frac{(1-\kappa x^2)^{3/2}}{3\kappa}
 =\frac{1}{3\kappa}-\frac{x^2}{2}+\mathcal O(\kappa x^4).
\end{equation}
In the overlap, the component growing inward has modulus
$e^{1/(3\kappa)}x^{-1/2}e^{-x^2/2}[1+o(1)]$. The zero energy confining solution $x e^{-x^2/2}U(3/4,3/2,x^2)$ has the same $x$ dependence with the unit coefficient and takes the value $\sqrt{\pi}/\Gamma(3/4)$ at
the origin. The same inward matching and current identity then give
\begin{equation}\label{eq:emptyjost}
 -\operatorname{Im}\mathcal R_{\rm dS}
 \sim\frac{\Gamma^2(3/4)}{\pi}\,e^{-S_{\rm dS}} .
\end{equation}
Form the ratio at the same time $\kappa>0$ in both models. The common exponential cancels in the limit $L_{\rm dS}/\ell_{\rm P}\to\infty$,
giving
\begin{equation}\label{eq:casimirratio}
 \frac{-\operatorname{Im}\mathcal R_{\rm C}}
      {-\operatorname{Im}\mathcal R_{\rm dS}}
 \sim\left[\frac{\Gamma(359/480)}{\Gamma(3/4)}\right]^2
           (6\pi)^{1/240}
           \left(\frac{L_{\rm dS}}{\ell_{\rm P}}\right)^{1/120}.
\end{equation}
The conversion from $d/dx$ to $d/da$ cancels from the ratio.
At a common fixed boundary amplitude $|u(0)|$, the scalar vacuum enhances the outgoing current by a power of $L_{\rm dS}/\ell_{\rm P}$, while both currents retain the leading exponential suppression
$\exp[-\pi(L_{\rm dS}/\ell_{\rm P})^2]$.
\section{Discussion and conclusions}\label{sec:discussion}

A massless and conformally coupled scalar field vacuum contributes $E_{\rm C}=1/(240a)$ to the WDW equation. The associated radiation term gives $-\tfrac{1}{240}\ln S_{\rm dS}$ in twice the barrier action,
where $S_{\rm dS}=\pi(L_{\rm dS}/\ell_{\rm P})^2$ is the entropy of empty de Sitter space. For $g_q=0$, varying the dimensionless radiation energy $E$ gives
\[
 -2\left.\frac{\partial I(\kappa,E)}{\partial E}\right|_{\kappa}
 =\int_{x_-}^{x_+}\frac{dx}{p_B(x)}
 =\int_{\tau_-}^{\tau_+}\frac{d\tau}{a_E(\tau)} .
\]
The second equality follows from $p_B=x\,da_E/d\tau$ on the increasing Euclidean segment. In the interval $a_-\ll a\ll L_{\rm dS}$, the Euclidean proper time speed approaches unity, so each logarithmic interval in the scale factor contributes approximately the same conformal time. The leading ordering-dependent change in the momentum is
$g_q/(2x^3)$ at intermediate radii. It is integrable at large values of the scale factor. Accounting for the displaced turning points gives
the finite shift $2\mathcal C(g_q,1/120)$ in Eq.~\eqref{eq:generalentropy}
for every fixed $g_q<1/57600$, including the critical ordering
$q=-1$ with $g_q=-1/4$.

For factor ordering $ q=0$, we showed that $-\operatorname{Im}\mathcal R_{\rm C}$ is the outward flux per unit squared boundary amplitude. At equal $\Lambda$ and boundary amplitude, the asymptotic enhancement is proportional to $S_{\rm dS}^{1/240}$, as in Eq.~\eqref{eq:casimirratio}.
Each flux carries the leading suppression $e^{-S_{\rm dS}}$.
The gamma function factor comes from
the values of the two confining oscillator solutions at the origin. The matching of Sec.~\ref{sec:jost} also applies when the common amplitude
is specified at a fixed radius $a_{\rm m}$ with
$\ell_{\rm P}\ll a_{\rm m}\ll L_{\rm dS}$ in the forbidden region. The same entropy power then follows, with its finite coefficient determined by the oscillator values at $a_{\rm m}$.

Our results show that the limit $L_{\rm dS}/\ell_{\rm P}\to\infty$ makes the outer turning surface weakly curved. Also, the inner radius tends to $\ell_{\rm P}/\sqrt{180\pi}$, where $\ell_{\rm P}^4\mathcal K(a_-)\to24(180\pi)^2$. As the retained radiation is traceless, this large curvature is compatible with a small Ricci scalar. At the inner turning surface the anomaly trace approaches twice the Casimir density in magnitude. On this background, Eq.~\eqref{eq:traceenergy} gives a constant and an $a^{-8}$ term in the particular solution for the anomaly energy density. Its conserved term, i.e., $a^{-4}$, must be fixed using the quantum state and the renormalization conditions.

In addition to fixing the matter subtraction and the finite gravitational curvature couplings, a semiclassical extension should solve for the geometry with a given quantum state. In certain conformal field cosmologies, the anomaly screens the Casimir source \cite{BarvinskyDeffayetKamenshchik2008}. In this study, for the outgoing state, the questions are whether a finite inner turning sphere survives and whether a net radiation term remains at intermediate radii. In the reduced WDW equation, a positive density $A/a^4$ corresponds to $E=4\pi^2 A$ and contributes $-2\pi^2 A$ to the coefficient of $\ln S_{\rm dS}$ in twice the barrier action. In future studies, the renormalized solution can be tested against this result wherever the Einstein kinetic term dominates across a growing interval of radii.

If we assume $N_{\rm s}$ identical and independent conformal scalar fields in the model, for $L_{\rm dS}^2\gg N_{\rm s}\ell_{\rm P}^2$, the resulting reduced inner radius is approximately $\ell_{\rm P}\sqrt{N_{\rm s}/(180\pi)}$. Then, the anomaly trace at this radius approaches twice the Casimir density in magnitude. A large $N_{\rm s}$ calculation would test whether this larger inner radius is still present when the matter backreaction is included.

Furthermore, the relative saddle weights are determined by the determinant of fluctuations as well as the boundary conditions that apply to the outgoing state. When we integrate out the scalar field, its determinant appears in the effective action. The remaining fluctuations are those of the retained degrees of freedom 
\cite{BarvinskyNesterov2012,Honda2024,YamadaRegularization2026}. A physical probability comparison also necessitates a physical inner product and the specification of the initial state. An extension with a dynamical matter clock could define conditional probabilities for the expanding branch \cite{DeBarros2007, FeinbergPeleg1995}. The test for matched renormalized couplings is whether the logarithm of the scalar-to-empty probability ratio includes $+\tfrac{1}{240}\ln S_{\rm dS}$.

\appendix
\section{Derivation of the logarithmic asymptotics}\label{app:asymptotic}
For one real conformal scalar and $g_q=0$, the change of variables
\[
 z=\sqrt{\kappa}\,x=\frac{a}{L_{\rm dS}},\qquad
 \delta=\frac{\kappa}{120}
 =\frac{1}{180\pi}\left(\frac{\ell_{\rm P}}{L_{\rm dS}}\right)^2
 =\frac{1}{180S_{\rm dS}}
\]
puts the barrier action of Eq.~\eqref{eq:barrier} in the form
\begin{equation}
 I_0(\kappa)=\frac{J(\delta)}{\kappa},\qquad
 J(\delta)=\int_{z_-}^{z_+}\!dz\,\sqrt{z^2(1-z^2)-\delta},\qquad
 z_\pm^2=\frac{1\pm\sqrt{1-4\delta}}{2}.
\end{equation}
For $0<\delta<1/4$ the turning points are simple. The integrand
vanishes at both, so differentiation gives
\begin{equation}\label{eq:Jprime}
 J'(\delta)=-\frac12\int_{z_-}^{z_+}
 \frac{dz}{\sqrt{(z^2-z_-^2)(z_+^2-z^2)}} .
\end{equation}
The substitution $z^2=z_+^2-(z_+^2-z_-^2)\sin^2\theta$ reduces the
integral to $\mathrm K(k)/z_+$, where $\mathrm K$ is the complete
elliptic integral of the first kind with modulus
$k=\sqrt{1-z_-^2/z_+^2}$. As $\delta\to0$, $z_+=1+\mathcal O(\delta)$
and the complementary modulus is $k'=z_-/z_+=\sqrt{\delta}\,[1+\mathcal
O(\delta)]$. The expansion $\mathrm K(k)=\ln(4/k')+\mathcal
O(k'^2|\ln k'|)$ \cite{DLMF} therefore gives
\begin{equation}\label{eq:asymptoticderivative}
 \int_{z_-}^{z_+}\frac{dz}{\sqrt{z^2(1-z^2)-\delta}}
 =\frac12\ln\!\left(\frac{16}{\delta}\right)
 +\mathcal O\!\left(\delta|\ln\delta|\right).
\end{equation}
Integrating Eq.~\eqref{eq:Jprime} from $J(0)=\int_0^1
z\sqrt{1-z^2}\,dz=1/3$ yields
\begin{equation}
 J(\delta)=\frac13+\frac{\delta}{4}
 \left[\ln\!\left(\frac{\delta}{16}\right)-1\right]
 +\mathcal O\!\left(\delta^2|\ln\delta|\right).
\end{equation}
Substituting $\delta=\kappa/120$ gives Eq.~\eqref{eq:asymptoticI}.
With $S_{\rm dS}=2/(3\kappa)$, the result becomes
\[
 2I_0=S_{\rm dS}-\frac{\ln(2880S_{\rm dS})+1}{240}
 +\mathcal O\!\left(\frac{\ln S_{\rm dS}}{S_{\rm dS}}\right).
\]
The logarithm comes from the interval $z_-\ll z\ll1$, where the integrand in Eq.~\eqref{eq:Jprime} is proportional to $1/z$. As $L_{\rm dS}/\ell_{\rm P}\to\infty$, the lower endpoint in these units obeys $z_-=a_-/L_{\rm dS}\sim\sqrt{\delta}$. In Planck units the same turning radius remains finite, $a_-/\ell_{\rm P}\to1/\sqrt{180\pi}$.

\section{Finite ordering shift and range of validity}\label{app:ordering}
Let $g=g_q$, $g_*=1/57600$, and $y=x^2=(3\pi/2)(a/\ell_{\rm P})^2$. For fixed $g<g_*$ and sufficiently small $\kappa>0$, write the turning-point polynomial as
\[
 F_\kappa(y,g)=y^2-\kappa y^3-\frac{y}{120}+g
 =\kappa(y-y_s)(y-y_b)(y_+-y),\qquad y_s<y_b<y_+ .
\]
The outer barrier lies between $y_b$ and $y_+$. Its action is
$I_g(\kappa)=\tfrac12\int_{y_b}^{y_+}\sqrt{F_\kappa(y,g)}\,dy/y$. Both endpoint terms vanish upon differentiation in $g$, giving Eq.~\eqref{eq:gderivative}.

To justify taking the limit under the integral, restrict $g$ to a compact interval $H\subset(-\infty,g_*)$. The two finite roots converge uniformly to the simple roots of $F_0$,
\[
 y_b\longrightarrow r_+(g),\qquad y_s\longrightarrow r_-(g),\qquad
 r_\pm(g)=\frac{1\pm\sqrt{1-57600g}}{240}.
\]
Both $r_+$ and $r_+-r_-$ have positive lower bounds on $H$. The root
sum gives $\kappa y_+=1-\kappa(y_b+y_s)\to1$ uniformly. Choose $M$
larger than twice the absolute values of the
finite roots throughout $H$. On $[y_b,M]$, the substitution
$y=y_b+(M-y_b)t^2$, $0\le t\le1$, cancels the lower-endpoint
singularity and gives uniform convergence of the transformed integrand.
On $[M,y_+]$, the factorization gives
\[
 \frac{1}{y\sqrt{F_\kappa(y,g)}}\le
 \frac{C_H}{y^2\sqrt{1-y/y_+}},
\]
with $C_H$ independent of $M$ and of sufficiently small $\kappa$. For $y_+>2M$, the integrals of this bound below and above $y_+/2$ are $\mathcal O(M^{-1})$ and $\mathcal O(y_+^{-1})$, respectively.
The limiting integrand also has an $\mathcal O(M^{-1})$ tail. Thus Eq.~\eqref{eq:limitderivative} holds locally uniformly in $g$, which permits integration from $0$ to any fixed $g<g_*$.

With $v=1/y$, the derivative of the finite shift becomes
\[
 \frac{\partial\mathcal C}{\partial g}(g,1/120)
 =\frac14\int_0^{1/r_+}\frac{dv}{\sqrt{(1-r_+v)(1-r_-v)}} .
\]
Setting $t=\sqrt{1-r_+v}$ and using $r_++r_-=1/120$ and $r_+r_-=g$
gives
\begin{align}
 \frac{\partial\mathcal C}{\partial g}(g,1/120)
 &=\frac{\arctan(240\sqrt{-g})}{4\sqrt{-g}}, && g<0,\\
 \frac{\partial\mathcal C}{\partial g}(g,1/120)
 &=\frac{\operatorname{artanh}(240\sqrt g)}{4\sqrt g}, && 0<g<g_* .
\end{align}
Both expressions tend to $60$ at $g=0$. Integration with
$\mathcal C(0,1/120)=0$ gives the finite shift in Eq.~\eqref{eq:Cgeneral}. For each fixed $g<g_*$, the coefficient of $\ln S_{\rm dS}$ in $2I_g$
is therefore $-1/240$.

At $g=g_*$, the limiting polynomial has a double root at $y_*=1/240$.
For $\kappa>0$, the equation $F_\kappa=(y-y_*)^2-\kappa y^3=0$
gives two distinct finite roots at sufficiently small $\kappa$,
\begin{equation}\label{eq:criticalsplit}
 y_{s,b}=\frac{1}{240}\mp\frac{\sqrt{\kappa}}{240^{3/2}}
 +\mathcal O(\kappa),\qquad
 \sqrt{\kappa}=\sqrt{\frac{2}{3\pi}}\,\frac{\ell_{\rm P}}{L_{\rm dS}} .
\end{equation}
Taking $\kappa\to0$ first and then $g\uparrow g_*$ gives
$\mathcal C\to(\ln2)/480$, with a logarithmically divergent derivative. The proof above requires a uniform lower bound on $r_+-r_-$ and leaves the joint limit open. For fixed $g>g_*$ and sufficiently small $\kappa$, the two finite roots and the inner classically allowed interval disappear.

\phantomsection
\bibliographystyle{jsty3-author}
\bibliography{refs}
\end{document}